\pdfoutput=1
\documentclass[11pt,a4paper]{article}
\usepackage[utf8]{inputenc}
\usepackage[T1]{fontenc}
\usepackage{lmodern,microtype}
\usepackage[margin=2.5cm]{geometry}
\usepackage{amsmath,amssymb,amsthm,booktabs,array,xcolor,framed}
\usepackage{float}
\usepackage[hidelinks]{hyperref}

\newcommand{\lnq}{\ln_q}

\theoremstyle{plain}
\newtheorem{theorem}{Theorem}
\newtheorem{proposition}{Proposition}
\newtheorem{lemma}{Lemma}
\theoremstyle{definition}
\newtheorem{definition}{Definition}
\theoremstyle{remark}
\newtheorem{remark}{Remark}

\title{Before reaching infinity: the Tsallis logarithm as a finite stage of the Briggs--Halley construction}
\author{Pablo Diniz Batista\\
\small Instituto Federal de Brasília (IFB), Campus Ceilândia\\
\small QNN 26, Área Especial, Ceilândia, DF, 72220-260, Brazil\\
\small \texttt{pablo.batista@ifb.edu.br}}
\date{}

\begin{document}
\maketitle

\begin{abstract}
This paper presents an analytical and pedagogical reconstruction of the Tsallis q-logarithm ($\lnq$) from the classical definition of the natural logarithm as a limit of $n$-th roots, studied by Henry Briggs and Edmund Halley in the seventeenth century and systematized by Leonhard Euler in the eighteenth. Under the reparametrization $1/n=1-q$, the Briggs--Halley sequence $L_n(x)=n(x^{1/n}-1)$ coincides with $\lnq(x)$ at $q=1-1/n$. The identification is elementary, and its value lies in what it makes visible: each algebraic property of the finite stage $n$ --- power series, inverse, product rule --- is a property of $\lnq$, and the cross term of pseudo-additivity is the second-order term of a product of $n$-th roots. Negative indices give the lower Briggs sequence, so that $q=1\mp1/m$ bracket $\ln x$ from both sides and the duality $q\leftrightarrow2-q$ exchanges the two bounds. The identity with the Box--Cox transformation is also recalled. To the author's knowledge, two observations are new. First, the inaccuracy of Briggs' factor $1/\ln10$ in the 17th decimal place is, up to rounding, the residue of stopping at $n=2^{54}$. Second, $\lnq$ is an ordinary logarithm in a variable base, $\lnq(x)=\log_{b(x,q)}(x)$ with $b(x,q)>1$, whose logarithm is the generating function of the Bernoulli numbers; in this base the duality takes the closed form $b(x,2-q)=x^{1-q}\,b(x,q)$, and the whole asymmetry of the base under $x\mapsto1/x$ comes from the Bernoulli number $B_1$.

\end{abstract}

\section{Introduction: the many faces of the logarithm}

The natural logarithm admits several equivalent and conceptually distinct definitions. In standard courses of Calculus and Real Analysis, four main approaches compete for the role of primary definition:
\begin{itemize}
\item The \emph{geometric definition}, based on the quadrature of the rectangular hyperbola $y=1/t$, investigated by Grégoire de Saint-Vincent and Alphonse Antonio de Sarasa in the 1640s, in which $\ln(x)=\int_1^x t^{-1}\,dt$ for every $x>0$.
\item The \emph{functional definition}, adopted in modern treatises on Analysis, which first construct the exponential function through the power series $\exp(y)=\sum_{k=0}^{\infty}y^k/k!$ and define $\ln:(0,+\infty)\to\mathbb{R}$ as its inverse function.
\item The \emph{power-series definition}, inaugurated by Nicolaus Mercator and James Gregory in 1668, which expresses the logarithm, locally or globally, as the sum of infinite series.
\item The \emph{root-limit definition}, formulated computationally by Henry Briggs in 1624~[1] and given analytic form by Edmund Halley in 1695~[2], according to which $\ln(x)=\lim_{n\to\infty}n\left(\sqrt[n]{x}-1\right)$ for every $x>0$. Leonhard Euler adopted this definition in the \emph{Introductio in analysin infinitorum}~[3], together with $e^x=\lim_{n\to\infty}\left(1+\frac{x}{n}\right)^n$, and showed that each function is the inverse of the other~[4].
\end{itemize}

When one turns to contemporary generalizations, such as the q-logarithm introduced by Constantino Tsallis in 1994~[17] within the nonextensive statistical mechanics he proposed in 1988~[14,16], the usual presentation follows a top-down route: the expression $\lnq(x)=(x^{1-q}-1)/(1-q)$ is postulated, the function is defined by the integral $\int_1^x t^{-q}\,dt$, or it is obtained as the inverse of the q-exponential, the solution of the nonlinear differential equation $dy/dx=y^q$. Although formally rigorous, these approaches may lead to the interpretation that the Tsallis logarithm is a deformation introduced \emph{ad hoc} to accommodate complex systems.

This work proposes an alternative reading. Starting exclusively from the approximating sequence of Briggs and Halley,
\[
L_n(x)=n\left(x^{1/n}-1\right),
\]
and replacing the discrete ratio $1/n$ by the continuous parameter $1-q$, every identity of the finite stage $n$ becomes an identity of the Tsallis logarithm. Freezing the limiting process at a finite index, one reads off:
\begin{enumerate}
\item the closed form of the q-logarithm and of its inverse, the q-exponential;
\item the binomial deformation of the Mercator series, governed by Pochhammer symbols;
\item the pseudo-additivity law $\lnq(xy)=\lnq(x)+\lnq(y)+(1-q)\lnq(x)\lnq(y)$, whose cross term is the second-order term of a product of $n$-th roots;
\item a two-sided bracket of $\ln x$: positive indices give $q=1-1/m$ and approach $\ln x$ from above, negative indices give $q=1+1/m$ and approach it from below.
\end{enumerate}
The identification $\lnq=L_{1/(1-q)}$ is elementary and has appeared in other notations~[10--12]; the reconstruction is offered as a pedagogical and historical reading. The paper also contains two observations that, to the author's knowledge, are new: the quantitative reading of the inaccuracy of Briggs' factor (Section~2) and the representation of $\lnq$ as a logarithm with a variable base of definite structure (Section~6).

\section{The classical root-limit construction (Briggs and Halley)}

In the early seventeenth century, the preparation of the first logarithmic tables required purely arithmetical methods capable of converting astronomical multiplications into additions. In his \emph{Arithmetica Logarithmica} (1624)~[1], Henry Briggs observed that, by extracting successive square roots of a positive real number $x$ --- which amounts to computing $x^{1/n}$ for increasingly large indices $n=2^k$ ---, the result rapidly approaches 1, while the excess $x^{1/2^k}-1$ becomes directly proportional to the logarithm of $x$. Seventy-one years later, in a paper published in the \emph{Philosophical Transactions of the Royal Society}~[2], Edmund Halley gave this observation a definitive analytic form, describing the logarithm as the product of an infinitely large index and the infinitely small difference between the corresponding root and unity. In 1748, Euler incorporated the same construction into Chapter~7 of the \emph{Introductio}~[3], writing $\ln(1+x)=i\left((1+x)^{1/i}-1\right)$ for infinitely large $i$.

A modern reading of Briggs' numerical work, by Bruce~[5], shows that this definition is already implicitly present in the \emph{Arithmetica Logarithmica}. Briggs extracted 54 successive square roots of 10, the last ones carrying 32 decimal places~[1, pp.~10--11; 6], and observed that, beyond a certain point, the excesses over unity behave proportionally. In the notation of the present work, this amounts to computing $L_n(10)$ with $n=2^{54}$:
\[
L_{2^{54}}(10)=2^{54}\left(10^{1/2^{54}}-1\right)=2.3025850929940458\ldots,
\]
a value that agrees with $\ln 10$ to sixteen significant digits. Briggs, therefore, stopped at a finite index, large enough for his purposes.

The finite index even produced a quantifiable effect in Briggs' table. From the last roots he obtained, by proportion, the factor $\alpha\approx0.434294481903251804$, which relates the excess of a root over unity to its decimal logarithm and corresponds, in modern notation, to $1/\ln10$. As Roegel observes~[6], this value is exact only to the 16th decimal place, since $1/\ln10=0.43429448190325182765\ldots$. In the language of the present work, the discrepancy has a structural origin: up to the rounding of the numbers Briggs divided, his factor is
\[
\alpha=\frac{2^{-54}}{10^{1/2^{54}}-1}=\frac{1}{L_{2^{54}}(10)}=0.4342944819032517998\ldots,
\]
and, since $L_n(x)=\ln x+\frac{(\ln x)^2}{2n}+O(n^{-2})$, its difference from $1/\ln10$ is approximately $-1/(2n)=-2^{-55}$. Numerically, $1/L_{2^{54}}(10)-1/\ln10=-2.776\times10^{-17}$, whereas Briggs' factor deviates by $-2.365\times10^{-17}$: the finite index accounts for the sign and the order of magnitude of the discrepancy, and the remaining $4\times10^{-18}$ comes from the rounding of the numbers Briggs divided. The inaccuracy in the 17th decimal place is therefore, up to rounding, the residue of having stopped at a finite index. It is this interruption at a finite index that the present work takes as its starting point.

\begin{definition}[Pre-logarithmic sequence of order $n$]
For each integer $n\ge1$ and each real $x>0$, the approximating function of order $n$ is defined by
\begin{equation}
L_n(x)=n\left(x^{1/n}-1\right),\label{eq:Ln}
\end{equation}
where $x^{1/n}=\sqrt[n]{x}$ denotes the unique positive real $n$-th root of $x$.
\end{definition}

For the definition of the natural logarithm as $\lim_{n\to\infty}L_n(x)$ to be rigorous and free of circularity, the root $\sqrt[n]{x}$ must be grounded solely on the completeness of the real numbers (through the existence of suprema), without prior recourse to exponentials or logarithms. Convergence of the sequence then follows from the inequality between the arithmetic and geometric means (AM--GM). For completeness, a classical proof of this result, based only on that inequality, is given below.

\begin{theorem}[Monotonicity and convergence of $L_n(x)$]
For every $x>0$ with $x\neq1$, the sequence $\{L_n(x)\}_{n\ge1}$ is strictly decreasing and bounded below. Consequently, the limit
\begin{equation}
\ln(x)=\lim_{n\to\infty}n\left(x^{1/n}-1\right)\label{eq:lnlim}
\end{equation}
exists and is finite for every $x>0$, with $\ln(1)=0$.
\end{theorem}

\begin{proof}
If $x=1$, then $L_n(1)=0$ for every $n\ge1$. Assume $x>0$, $x\neq1$.

\emph{Monotonicity.} Applying the strict AM--GM inequality to the $n+1$ positive numbers formed by $n$ copies of $x^{1/n}$ and one copy of $1$ (which are not all equal), one obtains
\[
\frac{n\,x^{1/n}+1}{n+1}>\left[\left(x^{1/n}\right)^n\cdot1\right]^{\frac{1}{n+1}}=x^{\frac{1}{n+1}}.
\]
Subtracting 1 from both sides,
\[
\frac{n\left(x^{1/n}-1\right)}{n+1}>x^{\frac{1}{n+1}}-1
\quad\Longrightarrow\quad
n\left(x^{1/n}-1\right)>(n+1)\left(x^{\frac{1}{n+1}}-1\right),
\]
that is, $L_n(x)>L_{n+1}(x)$ for every $n\ge1$.

\emph{Lower bound.} For every $n\ge1$,
\[
L_n(x)+L_n\!\left(\tfrac1x\right)=n\left(x^{1/n}+x^{-1/n}-2\right)=n\left(x^{\frac{1}{2n}}-x^{-\frac{1}{2n}}\right)^2>0.
\]
Since $1/x\neq1$, the sequence $L_n(1/x)$ is also decreasing, so that
\[
L_n\!\left(\tfrac1x\right)\le L_1\!\left(\tfrac1x\right)=\frac1x-1.
\]
Hence
\[
L_n(x)>-L_n\!\left(\tfrac1x\right)\ge1-\frac1x,\qquad\forall n\ge1.
\]
Being monotonically decreasing and bounded below by $1-1/x$, the sequence converges by the Monotone Convergence Theorem.
\end{proof}

From Theorem~1, the fundamental functional property of logarithms can be proved without differential or integral calculus, by working directly with the algebra of $n$-th roots.

\begin{proposition}[Additivity in the limit]
For any positive reals $x$ and $y$, $\ln(xy)=\ln(x)+\ln(y)$.
\end{proposition}

\begin{proof}
For each $n\ge1$,
\[
L_n(xy)=n\left(x^{1/n}y^{1/n}-1\right)=n\left(x^{1/n}y^{1/n}-y^{1/n}+y^{1/n}-1\right)=y^{1/n}L_n(x)+L_n(y).
\]
Since $\lim_{n\to\infty}y^{1/n}=1$ for every $y>0$, taking the limit gives $\ln(xy)=\ln(x)+\ln(y)$.
\end{proof}

\begingroup
\begin{lemma}[The logarithm as a bijection]\label{lem:bij}
For every $x>0$,
\begin{equation}
1-\frac1x\le\ln x\le x-1,\label{eq:bounds}
\end{equation}
and $\ln:(0,+\infty)\to\mathbb{R}$ is continuous, strictly increasing and onto. Consequently $\ln$ has an inverse $\exp:\mathbb{R}\to(0,+\infty)$, real powers are defined by $x^a=\exp(a\ln x)$, and for $a=1/n$ they coincide with the $n$-th roots of Definition~1.
\end{lemma}

\begin{proof}
The bounds~\eqref{eq:bounds} follow from Theorem~1: the limit of a decreasing sequence does not exceed its first term $L_1(x)=x-1$, and the lower bound $1-1/x$ passes to the limit. For $y>x>0$, Proposition~1 and~\eqref{eq:bounds} give $\ln y-\ln x=\ln(y/x)\ge1-x/y>0$, so $\ln$ is strictly increasing. Continuity at $x_0$ follows from $|\ln x-\ln x_0|=|\ln(x/x_0)|\le\max\left(|x/x_0-1|,\,|1-x_0/x|\right)$. Since $\ln2\ge\frac12$ and $\ln(2^{\pm k})=\pm k\ln2$, the function is unbounded in both directions, and the intermediate value theorem makes it onto $\mathbb{R}$. Finally, $n\ln\left(x^{1/n}\right)=\ln x$ by Proposition~1, so $\exp\left(\tfrac1n\ln x\right)=x^{1/n}$.
\end{proof}
\endgroup

\section{From Newton's binomial to the series of Mercator and Gregory}

Before introducing the Tsallis parameter, we examine how the sequence $L_n(x)$ relates to the power-series definition of the logarithm. The argument of this section follows, in broad lines, that of Halley~[2], who obtained the Mercator--Gregory series from his definition by means of a binomial expansion~[5]; the same route was later taken up and systematized by Euler in Chapter~7 of the \emph{Introductio}~[3], with an infinitely large index. The binomial expansion of $\sqrt{1+x}$ itself already appears, empirically, in the difference method Briggs used to shorten root extraction~[1, pp.~15--17], as shown by Whiteside~[7] and Roegel~[6]. The difference, which is the central point of this work, is that here the index $n$ remains finite: the limit is taken only at the last step, and it is the pre-limit expansion~\eqref{eq:prelim} that will be reinterpreted in Section~4.

Let $x=1+u$, with $|u|<1$. Applying Newton's generalized binomial series to $(1+u)^{1/n}$,
\[
(1+u)^{1/n}=1+\sum_{k=1}^{\infty}\binom{1/n}{k}u^k=1+\sum_{k=1}^{\infty}\frac{\frac1n\left(\frac1n-1\right)\left(\frac1n-2\right)\cdots\left(\frac1n-k+1\right)}{k!}\,u^k.
\]
Subtracting 1 and multiplying by $n$, the outer factor $n$ cancels the factor $1/n$ present in the numerator of each term:
\begin{equation}
L_n(1+u)=u+\frac{\frac1n-1}{2!}u^2+\frac{\left(\frac1n-1\right)\left(\frac1n-2\right)}{3!}u^3+\cdots=u+\sum_{k=2}^{\infty}\frac{\prod_{j=1}^{k-1}\left(\frac1n-j\right)}{k!}\,u^k.\label{eq:prelim}
\end{equation}
This pre-limit expansion contains all the analytic information of the classical logarithmic series.

\begin{proposition}[Emergence of the Mercator series]
For every $u\in(-1,1)$, taking the limit $n\to\infty$ in~\eqref{eq:prelim} recovers the Mercator series~[8]:
\begin{equation}
\ln(1+u)=\sum_{k=1}^{\infty}\frac{(-1)^{k-1}}{k}u^k=u-\frac{u^2}{2}+\frac{u^3}{3}-\frac{u^4}{4}+\cdots\label{eq:mercator}
\end{equation}
\end{proposition}

\begin{proof}
For each fixed $k\ge2$, as $n\to\infty$ the coefficient of $u^k$ in~\eqref{eq:prelim} converges to
\[
\frac{(-1)(-2)\cdots(-(k-1))}{k!}=\frac{(-1)^{k-1}(k-1)!}{k!}=\frac{(-1)^{k-1}}{k}.
\]
Moreover, for every $n\ge1$ and every $j\ge1$ one has $\left|\frac1n-j\right|<j$, so that each term of~\eqref{eq:prelim} is bounded in absolute value by $\frac{(k-1)!}{k!}|u|^k=|u|^k/k$. Since $\sum_k|u|^k/k$ converges for $|u|<1$, the Weierstrass M-test guarantees uniform convergence in $n$, which justifies interchanging the limit and the sum.
\end{proof}

\begin{remark}[Global extension through the Gregory series]
Although the Mercator series~\eqref{eq:mercator} defines $\ln(x)$ only on the interval $(0,2]$, combining the expansions of $\ln(1+v)$ and $-\ln(1-v)$ for $|v|<1$, followed by the bijective change of variable $x=\frac{1+v}{1-v}$ (that is, $v=\frac{x-1}{x+1}$), yields the Gregory series:
\begin{equation}
\ln(x)=2\sum_{k=0}^{\infty}\frac{1}{2k+1}\left(\frac{x-1}{x+1}\right)^{2k+1},\qquad\forall x>0.\label{eq:gregory}
\end{equation}
Unlike the Mercator expansion, the series~\eqref{eq:gregory} converges for every positive real $x$, with geometric ratio $\left(\frac{x-1}{x+1}\right)^2<1$. Convergence is fast near $x=1$ and becomes progressively slower as $x\to0^+$ or $x\to+\infty$, when this ratio approaches 1. The third row of Table~1 follows from~\eqref{eq:mercator} applied to $\ln x=-\ln(1-u)$ with $u=1-1/x$; the series converges for $-1\le u<1$, that is, for $x\ge1/2$.
\end{remark}

\begin{table}[H]
\centering\small
\caption{Comparison of the main power-series representations of the natural logarithm.}
\renewcommand{\arraystretch}{1.6}
\begin{tabular}{lll}
\toprule
Representation & Series expression & Domain of convergence\\
\midrule
Mercator series & $\displaystyle\ln(x)=\sum_{k=1}^{\infty}\frac{(-1)^{k-1}}{k}(x-1)^k$ & $x\in(0,2]$ (slow at $x=2$)\\
Gregory series (artanh) & $\displaystyle\ln(x)=2\sum_{k=0}^{\infty}\frac{1}{2k+1}\left(\frac{x-1}{x+1}\right)^{2k+1}$ & all $x\in(0,+\infty)$\\
Expansion at infinity & $\displaystyle\ln(x)=\sum_{k=1}^{\infty}\frac1k\left(1-\frac1x\right)^k$ & $x\in[1/2,+\infty)$\\
\bottomrule
\end{tabular}
\end{table}

\section{Freezing the limit: the Tsallis logarithm as a pre-limit stage}

The preceding results make it possible to establish the relation that constitutes the main subject of this work. In the classical construction of Briggs and Halley, the index $n$ plays the role of an auxiliary parameter that must be sent to infinity in order to remove any discretization residue. We now examine what results from interrupting this process at a finite index.

In the definition $L_n(x)=n(x^{1/n}-1)$, the quantity that measures the distance from the logarithmic limit is the step $\varepsilon=1/n$. As $n$ grows, $\varepsilon\to0^+$. Dropping the requirement that $n$ be an integer and allowing the step to take any real value, parametrized as
\begin{equation}
\frac1n=1-q\iff q=1-\frac1n,\label{eq:param}
\end{equation}
the approximating expression $L_n(x)$ becomes the definition of the Tsallis q-logarithm:
\begin{equation}
\lnq(x)=\begin{cases}\dfrac{x^{1-q}-1}{1-q}, & q\neq1,\\[2mm] \ln(x), & q=1,\end{cases}\label{eq:lnq}
\end{equation}
valid for every $x>0$ and every $q\in\mathbb{R}$. Although the sequence~\eqref{eq:Ln} was introduced for integer $n$, the identities of this and the next section that involve only the algebra of $x^{1/n}$ --- in particular the expansion~\eqref{eq:prelim} and Theorem~2 --- hold for every real $n\neq0$. Real powers are defined by Lemma~\ref{lem:bij}, $x^a=\exp(a\ln x)$; there is therefore no circularity. Properties of $\lnq$ and $\exp_q$ are collected in~[20]. Values $q<1$ correspond to $n>0$ and values $q>1$ to $n<0$. Since the points $1-q=1/n$ accumulate at $q=1$, where $(x^{1-q}-1)/(1-q)$ is analytic, $\lnq$ is the unique analytic continuation in $q$ of the Briggs--Halley stages. The case $q=1$ corresponds precisely to the limit $n\to\infty$ (or $\varepsilon\to0$), in which L'Hôpital's rule ensures continuity with respect to the parameter:
\[
\lim_{q\to1}\frac{x^{1-q}-1}{1-q}=\lim_{q\to1}\frac{-x^{1-q}\ln(x)}{-1}=\ln(x).
\]
For fixed $x>0$, $\lnq(x)$ is strictly decreasing in $q$: with $a=1-q$, $\lnq(x)=(e^{a\ln x}-1)/a$ is the slope of the secant of the convex function $a\mapsto e^{a\ln x}$ through $a=0$, and this slope increases with $a$. For positive integer $n$ this is the monotonicity of Theorem~1.

The same structural correspondence holds for the exponential function. Inverting the relation $y=L_n(x)=n(x^{1/n}-1)$ with respect to $x$ gives the classical approximating sequence of Euler's exponential,
\[
x=\left(1+\frac yn\right)^n.
\]
Applying the same substitution $1/n=1-q$, under the condition $1+(1-q)y>0$, the Tsallis q-exponential appears:
\begin{equation}
\exp_q(y)=\left[1+(1-q)y\right]_+^{\frac{1}{1-q}},\qquad[z]_+=\max(z,0).\label{eq:expq}
\end{equation}
For $q<1$ the cut-off sets $\exp_q(y)=0$ when $1+(1-q)y\le0$. For $q>1$ the exponent $1/(1-q)$ is negative, and $\exp_q$ is defined for $y<1/(q-1)$, where it diverges.

This correspondence becomes particularly transparent in the notation of Martinez and co-workers~[10,11,12], who use the parameter $\tilde q=1-q$ and write the generalized logarithm as $\ln_{\tilde q}(x)=(x^{\tilde q}-1)/\tilde q$. With $\tilde q=1/n$, this expression is literally $L_n(x)$, and the ``generalized Euler number'' proposed by these authors, $e_{\tilde q}=(1+\tilde q)^{1/\tilde q}$, becomes $\left(1+\frac1n\right)^n$: Euler's own sequence for $e$, stopped at step $n$.

\begingroup
Negative indices also have a direct reading in the Briggs--Halley construction: they reproduce the lower sequence used in the proof of Theorem~1.

\begin{proposition}[Two-sided bracket]\label{prop:bracket}
For every integer $m\ge1$ and every $x>0$, $x\neq1$,
\begin{equation}
\ln_{1+1/m}(x)=m\left(1-x^{-1/m}\right)=-L_m\!\left(\tfrac1x\right),
\qquad
\ln_{1+1/m}(x)<\ln x<\ln_{1-1/m}(x)=L_m(x).\label{eq:bracket}
\end{equation}
\end{proposition}

\begin{proof}
The identity follows from~\eqref{eq:lnq} with $1-q=-1/m$. Since $L_m(x)$ and $L_m(1/x)$ decrease strictly to $\ln x$ and $-\ln x$ (Theorem~1), one has $L_m(x)>\ln x$ and $L_m(1/x)>-\ln x$.
\end{proof}

The two families $q=1-1/m$ and $q=1+1/m$ approach $\ln x$ from opposite sides, and the duality $\ln_{2-q}(x)=-\lnq(1/x)$~[18] exchanges them. For $m=1$ one recovers the classical bounds~\eqref{eq:bounds}: $\ln_0(x)=x-1$ and $\ln_2(x)=1-1/x$. In this reading, the regime $q\in(1,2]$, the one most used in nonextensive statistical mechanics, is the lower Briggs sequence, and the discrete points $q=1\mp1/m$ of the bracket span the whole interval $q\in[0,2]$.
\endgroup

We next consider the effect of this substitution on the binomial expansion~\eqref{eq:prelim}.

\begin{proposition}[The q-Mercator series as a pre-limit expansion]
For every $|u|<1$ and every $q\in\mathbb{R}$, the power-series expansion of $\lnq(1+u)$ coincides term by term with the binomial series of $L_n(1+u)$ under the identification $1/n=1-q$:
\begin{equation}
\lnq(1+u)=\sum_{k=1}^{\infty}(-1)^{k-1}\frac{(q)_{k-1}}{k!}u^k=u-\frac{q}{2!}u^2+\frac{q(q+1)}{3!}u^3-\frac{q(q+1)(q+2)}{4!}u^4+\cdots\label{eq:qmercator}
\end{equation}
where $(q)_{k-1}=q(q+1)\cdots(q+k-2)$ denotes the rising factorial (Pochhammer symbol), with $(q)_0=1$.
\end{proposition}

\begin{proof}
Substituting $1/n=1-q$ in the general term of order $k\ge2$ of~\eqref{eq:prelim}, each factor of the numerator becomes
\[
\frac1n-j=(1-q)-j=-(q+j-1),\qquad j=1,2,\ldots,k-1.
\]
Multiplying the $k-1$ factors,
\[
\prod_{j=1}^{k-1}\left(\frac1n-j\right)=(-1)^{k-1}q(q+1)\cdots(q+k-2)=(-1)^{k-1}(q)_{k-1}.
\]
Dividing by $k!$ and summing over $k\ge1$ gives~\eqref{eq:qmercator}. For $q=1$, $(1)_{k-1}=(k-1)!$, which cancels against $k!$ and returns the Mercator series~\eqref{eq:mercator}.
\end{proof}

\section{The anatomy of pseudo-additivity}

One of the most emphasized features in the literature on nonextensive statistical mechanics is that the Tsallis logarithm violates the additive property $\ln(xy)=\ln(x)+\ln(y)$, obeying instead a nonlinear composition rule known as pseudo-additivity. From the perspective developed here, this rule is an elementary algebraic identity of the sequence $L_n(x)$ for any finite $n$.

\begin{theorem}[Pre-limit identity and Tsallis pseudo-additivity]
For any real $n\neq0$ and any positive reals $x$ and $y$, the exact identity
\begin{equation}
L_n(xy)=L_n(x)+L_n(y)+\frac1n L_n(x)L_n(y)\label{eq:prelimid}
\end{equation}
holds. Under the substitution $1/n=1-q$, equation~\eqref{eq:prelimid} becomes the pseudo-additivity law of the Tsallis logarithm:
\begin{equation}
\lnq(xy)=\lnq(x)+\lnq(y)+(1-q)\lnq(x)\lnq(y).\label{eq:pseudo}
\end{equation}
\end{theorem}

\begin{proof}
From definition~\eqref{eq:Ln}, $x^{1/n}=1+\frac1nL_n(x)$ and, similarly, $y^{1/n}=1+\frac1nL_n(y)$. Multiplying the two equalities,
\[
(xy)^{1/n}=\left(1+\frac1nL_n(x)\right)\left(1+\frac1nL_n(y)\right)=1+\frac1n\left(L_n(x)+L_n(y)\right)+\frac{1}{n^2}L_n(x)L_n(y).
\]
Subtracting 1 and multiplying by $n$ gives~\eqref{eq:prelimid}. Replacing $L_n$ by $\lnq$ and $1/n$ by $1-q$ gives~\eqref{eq:pseudo}.
\end{proof}

Theorem~2 clarifies the structural meaning of the cross term $(1-q)\lnq(x)\lnq(y)$:
\begin{itemize}
\item in the classical asymptotic regime ($n\to\infty$, equivalently $q\to1$), the factor $1/n=1-q$ vanishes, suppressing the bilinear term and restoring the additive homomorphism $\ln(xy)=\ln(x)+\ln(y)$;
\item at any stage before infinity ($n<\infty$, equivalently $q\neq1$), the terms of order $1/n^2$ in the product of roots survive and generate the multiplicative coupling between $\lnq(x)$ and $\lnq(y)$.
\end{itemize}

\begin{remark}[Connection with the deformed q-algebra]
Borges~[15] and, independently, Nivanen, Le Méhauté and Wang~[19] systematized a deformed algebra in which the Tsallis logarithm formally recovers additivity through the q-product, defined for $x,y>0$ by
\[
x\otimes_q y=\left[x^{1-q}+y^{1-q}-1\right]_+^{\frac{1}{1-q}}.
\]
In the pre-limit language of this work, the q-product corresponds to the operation $x\otimes_q y=\left(x^{1/n}+y^{1/n}-1\right)^n$, which removes the cross term in~\eqref{eq:prelimid} and ensures that $\lnq(x\otimes_q y)=\lnq(x)+\lnq(y)$.
\end{remark}

\begingroup
\paragraph{Entropy.} The same product algebra governs the Tsallis entropy $S_q=\sum_i p_i\lnq(1/p_i)=\left(\sum_ip_i^q-1\right)/(1-q)$~[14,16]. For two independent systems $A$ and $B$, with joint probabilities $p^A_ip^B_j$, one has $\sum_{i,j}(p^A_ip^B_j)^q=\left[1+(1-q)S_q(A)\right]\left[1+(1-q)S_q(B)\right]$, hence
\[
S_q(A+B)=S_q(A)+S_q(B)+(1-q)\,S_q(A)\,S_q(B),
\]
the entropic counterpart of~\eqref{eq:pseudo}: the cross term is again the second-order term of a product.
\endgroup

\section{The q-logarithm as a variable-base logarithm}\label{sec:base}
\begingroup
Any function $f$ with $f(x)\neq0$ for $x\neq1$ can be written as $\log_{\beta(x)}(x)$, with $\ln\beta=\ln x/f(x)$; the representation is therefore generic, and the information lies in the structure of the base. For the Tsallis logarithm, the change-of-base formula $\log_bx=\ln x/\ln b$ gives
\begin{equation}
\lnq(x)=\log_{b(x,q)}(x),\qquad \ln b(x,q)=\frac{(1-q)\ln x}{x^{1-q}-1}.\label{eq:base}
\end{equation}
For example, for $q=1/2$ one has $\lnq(4)=2$ with $b=2$, since $\log_24=2$, and $\lnq(9)=4$ with $b=\sqrt3$, since $\log_{\sqrt3}9=4$. The subscript $q$ in $\lnq$ does not denote a base, as Martinez and co-workers point out for their $\ln_{\tilde q}$~[10]; the representation~\eqref{eq:base} shows that $\lnq$ admits a base with a definite structure, $b(x,q)$, which is not the parameter $q$ and varies with the argument. It also differs from the introduction of a fixed base $a$ into the q-logarithm proposed by Vizcarra~[13], in which the base is a parameter.

Setting $\tau=(1-q)\ln x=\ln x^{1/n}$, one has $x^{1-q}=e^\tau$, and~\eqref{eq:base} becomes
\begin{equation}
\ln b=\frac{\tau}{e^\tau-1}=\sum_{k=0}^{\infty}B_k\frac{\tau^k}{k!}=1-\frac\tau2+\frac{\tau^2}{12}-\cdots,\qquad|\tau|<2\pi,\label{eq:bernoulli}
\end{equation}
where $B_k$ are the Bernoulli numbers; the closed form $\tau/(e^\tau-1)$ holds for every real $\tau$, with value $1$ at $\tau=0$.

\begin{proposition}[Structure of the variable base]\label{prop:base}
The base $b(x,q)$ defined by~\eqref{eq:base}, with $b(1,q)=e$, has the following properties.
\begin{enumerate}
\item[(i)] \emph{One variable.} $b$ depends on $x$ and $q$ only through $\tau=\ln x^{1/n}$, the logarithm of the $n$-th root of $x$.
\item[(ii)] \emph{Range.} $b(x,q)>1$ for all $x$ and $q$, and $b$ takes every value in $(1,+\infty)$: $b\to1$ as $\tau\to+\infty$, $b=e$ at $\tau=0$, and $b\to+\infty$ as $\tau\to-\infty$.
\item[(iii)] \emph{Classical limit.} $b<e$ when $\tau>0$ and $b>e$ when $\tau<0$; as $q\to1$, $b\to e$ monotonically. For positive integer $n$ and $x>1$, $b$ approaches $e$ from below, in agreement with Theorem~1.
\item[(iv)] \emph{Duality.} $b(x,2-q)=b(1/x,q)=x^{1-q}\,b(x,q)$: inverting the argument multiplies the base by $x^{1-q}$. Equivalently, $\ln b(1/x,q)-\ln b(x,q)=\tau$: since $B_1=-1/2$ is the only nonzero Bernoulli number of odd index, the whole asymmetry of the base under $x\mapsto1/x$ comes from the linear term of~\eqref{eq:bernoulli}.
\end{enumerate}
\end{proposition}

\begin{proof}
Item (i) is~\eqref{eq:bernoulli}. The function $g(\tau)=\tau/(e^\tau-1)$ is positive, strictly decreasing, with $g(0)=1$, $g(+\infty)=0$ and $g(-\infty)=+\infty$; this gives (ii) and (iii), since $\tau$ is monotonic in $q$ for fixed $x$. For (iv), $\ln_{2-q}(x)=-\lnq(1/x)$ gives $b(x,2-q)=b(1/x,q)$; replacing $x$ by $1/x$ replaces $\tau$ by $-\tau$, and $g(-\tau)=\tau e^\tau/(e^\tau-1)=g(\tau)+\tau$, so that $b(1/x,q)=e^\tau\,b(x,q)=x^{1-q}\,b(x,q)$. Since $g(\tau)+\tau/2=\tfrac\tau2\coth\tfrac\tau2$ is even, the odd part of $g$ is $-\tau/2$, the term of $B_1$.
\end{proof}

\paragraph{Example.} For $q=1/2$ and $x=4$, (iv) gives $b(4,3/2)=4^{1/2}\cdot2=4$, and indeed $\ln_{3/2}4=1=\log_44$.

\begin{remark}[Non-additivity and the variable base]
For a constant base $b_0$, $\log_{b_0}(xy)=\log_{b_0}x+\log_{b_0}y$. The cross term in~\eqref{eq:pseudo} is therefore the signature of the dependence of the base on the argument: $b(xy,q)$, $b(x,q)$ and $b(y,q)$ are, in general, distinct. In terms of the value $u=\lnq(x)$ itself, and with $\varphi_q(u)=\ln\left(1+(1-q)u\right)/(1-q)$, one has $\varphi_q(u)=\ln x$ and
\[
\ln b(x,q)=\frac{\varphi_q(u)}{u}.
\]
The function $\varphi_q$ is the known isomorphism that turns the q-sum $u+v+(1-q)uv$ into the ordinary sum, the logarithm of the corresponding formal group~[23]; applied to the Tsallis entropy, $\varphi_q(S_q)$ is the additive R\'enyi entropy~[22]. The variable base is this isomorphism written as a multiplicative factor. The reading of pseudo-additivity as a change of base, together with the group structure of the variable bases and their extension to the Kaniadakis logarithm, is developed in a companion paper~[21].
\end{remark}
\endgroup

\section{Relation to the Box--Cox transformation}

The same pre-limit structure appears, independently, in applied statistics. Twenty-four years before Tsallis' paper~[14], Box and Cox~[9] introduced a parametric family of power transformations intended to stabilize the variance and bring skewed empirical data closer to a normal distribution:
\[
f_\lambda(x)=\begin{cases}\dfrac{x^\lambda-1}{\lambda}, & \lambda\neq0,\\[2mm] \ln(x), & \lambda=0.\end{cases}
\]
Comparison with~\eqref{eq:lnq} shows that the Box--Cox transformation is mathematically identical to the Tsallis logarithm under the reparametrization $\lambda=1-q=1/n$. In data analysis, the parameter $\lambda$ interpolates continuously between the square root ($\lambda=1/2$, that is, $n=2$ or $q=1/2$), the cube root ($\lambda=1/3$, $n=3$ or $q=2/3$) and the natural logarithm ($\lambda\to0$, $n\to\infty$ or $q\to1$). The identity is known in the literature on generalized logarithms; the pre-limit reading adds that each Box--Cox transformation with $\lambda=1/n$ is a stage of the Briggs--Halley construction.

\section{Concluding remarks}

Reconstructing the Tsallis logarithm from the limit $\lim_{n\to\infty}n(x^{1/n}-1)$ reveals the conceptual continuity between developments separated by four centuries. A tool devised in the seventeenth century by Henry Briggs and Edmund Halley to make astronomical computations feasible through successive roots, and systematized by Euler in the following century, carries, in its finite intermediate stages, the algebraic identities of the Tsallis logarithm at $q=1-1/n$ and, through negative indices, at $q=1+1/m$ (Table~2).

From a pedagogical point of view, this approach establishes a connection between elementary Calculus and advanced topics in Statistical Physics and Analysis: the student need not accept the q-logarithm and its pseudo-additivity as isolated postulates, but can recognize them as consequences of observing the behaviour of a function before the limiting process reaches infinity. A simple classroom activity follows from Section~2: computing $L_{2^k}(10)$ in a spreadsheet for $k=1,2,\ldots$ shows the error decreasing as $2^{-k}$, until, around $k\approx26$, double precision can no longer resolve the excess $10^{1/2^k}-1$ over unity. The students then see why Briggs needed 32 decimal places to reach $k=54$.

Two results of this reading go beyond the reconstruction. The inaccuracy of Briggs' factor in the 17th decimal place is, up to rounding, the residue $-1/(2n)$ of stopping at $n=2^{54}$. The Tsallis logarithm is an ordinary logarithm in a base $b(x,q)>1$ that depends only on $\tau=\ln x^{1/n}$, whose logarithm is the Bernoulli generating function (Proposition~\ref{prop:base}). The reading of pseudo-additivity as a change of base and the group structure of these bases are developed in~[21].

\begin{table}[H]
\centering\small
\caption{Structural summary of the order-$n$ approximation, the Tsallis deformation and the classical regime.}
\renewcommand{\arraystretch}{1.8}
\begin{tabular}{>{\raggedright}p{2.1cm}ccc}
\toprule
Element & Pre-limit ($n\in\mathbb{N}^*$) & Tsallis ($1-q=1/n$) & Classical ($q=1$)\\
\midrule
Logarithm & $n\left(x^{1/n}-1\right)$ & $\dfrac{x^{1-q}-1}{1-q}$ & $\ln(x)$\\
Inverse exponential & $\left(1+\dfrac yn\right)^n$ & $\left[1+(1-q)y\right]_+^{\frac{1}{1-q}}$ & $\exp(y)$\\
Product rule & $\begin{array}{c}L_n(x)+L_n(y)\\+\frac1nL_n(x)L_n(y)\end{array}$ & $\begin{array}{c}\lnq x+\lnq y\\+(1-q)\lnq x\lnq y\end{array}$ & $\ln x+\ln y$\\
Series in $1+u$ & $u+\displaystyle\sum_{k\ge2}\frac{\prod_{j=1}^{k-1}\left(\frac1n-j\right)}{k!}u^k$ & $\displaystyle\sum_{k\ge1}(-1)^{k-1}\frac{(q)_{k-1}}{k!}u^k$ & $\displaystyle\sum_{k\ge1}\frac{(-1)^{k-1}}{k}u^k$\\
\bottomrule
\end{tabular}
\end{table}

\section*{References}
\small\sloppy
\begin{enumerate}
\renewcommand{\labelenumi}{[\arabic{enumi}]}
\setlength{\itemsep}{2pt}
\item H. Briggs, \emph{Arithmetica Logarithmica} (Excudebat Gulielmus Iones, Londini, 1624).
\item E. Halley, A most compendious and facile method for constructing the logarithms, exemplified and demonstrated from the nature of numbers, without any regard to the hyperbola, with a speedy method for finding the number from the logarithm given, \emph{Philosophical Transactions of the Royal Society of London} \textbf{19}, 58--67 (1695). JSTOR:102280.
\item L. Euler, \emph{Introductio in analysin infinitorum}, vol.~1, ch.~7 (Marcum-Michaelem Bousquet, Lausannae, 1748). English translation: \emph{Introduction to Analysis of the Infinite}, Book~I, transl. J.~D. Blanton (Springer, New York, 1988).
\item E. Maor, \emph{e: The Story of a Number} (Princeton University Press, Princeton, 2009).
\item I. Bruce, The agony and the ecstasy -- the development of logarithms by Henry Briggs, \emph{The Mathematical Gazette} \textbf{86}(506), 216--227 (2002). doi:10.2307/3621843.
\item D. Roegel, A reconstruction of the tables of Briggs' \emph{Arithmetica logarithmica} (1624), LOCOMAT project, LORIA, Nancy (2011; last revised 2014). \url{https://locomat.loria.fr/briggs1624/briggs1624doc.pdf}.
\item D.~T. Whiteside, Henry Briggs: the binomial theorem anticipated, \emph{The Mathematical Gazette} \textbf{45}(351), 9--12 (1961).
\item N. Mercator, \emph{Logarithmotechnia} (Typis Guilielmi Godbid, Londini, 1668).
\item G.~E.~P. Box and D.~R. Cox, An analysis of transformations, \emph{Journal of the Royal Statistical Society, Series B (Methodological)} \textbf{26}(2), 211--252 (1964).
\item A.~S. Martinez, R.~S. González and C.~A.~S. Terçariol, Continuous growth models in terms of generalized logarithm and exponential functions, \emph{Physica A} \textbf{387}(23), 5679--5687 (2008). doi:10.1016/j.physa.2008.06.015.
\item A.~S. Martinez, R.~S. González and A.~L. Espíndola, Generalized exponential function and discrete growth models, \emph{Physica A} \textbf{388}(14), 2922--2930 (2009). doi:10.1016/j.physa.2009.03.035.
\item A.~S. Martinez, R.~S. González and C.~A.~S. Terçariol, Generalized probability functions, \emph{Advances in Mathematical Physics} \textbf{2009}, 206176 (2009). doi:10.1155/2009/206176.
\item V.~E. Vizcarra, Generalization of the logarithm function and of the exponential function with arbitrary base, preprint arXiv:0811.0360 (2008).
\item C. Tsallis, Possible generalization of Boltzmann--Gibbs statistics, \emph{Journal of Statistical Physics} \textbf{52}, 479--487 (1988). doi:10.1007/BF01016429.
\item E.~P. Borges, A possible deformed algebra and calculus inspired in nonextensive thermostatistics, \emph{Physica A} \textbf{340}(1--3), 95--101 (2004). doi:10.1016/j.physa.2004.03.082.
\item C. Tsallis, \emph{Introduction to Nonextensive Statistical Mechanics: Approaching a Complex World} (Springer, New York, 2009).
\item C. Tsallis, What are the numbers that experiments provide?, \emph{Química Nova} \textbf{17}, 468--471 (1994).
\item T. Leinster, \emph{Entropy and Diversity: The Axiomatic Approach} (Cambridge University Press, Cambridge, 2021). arXiv:2012.02113.
\item L. Nivanen, A. Le Méhauté and Q.~A. Wang, Generalized algebra within a nonextensive statistics, \emph{Reports on Mathematical Physics} \textbf{52}, 437--444 (2003). doi:10.1016/S0034-4877(03)80040-X.
\item T. Yamano, Some properties of q-logarithm and q-exponential functions in Tsallis statistics, \emph{Physica A} \textbf{305}(3), 486--496 (2002). doi:10.1016/S0378-4371(01)00567-2.
\item P.~D. Batista and V.~B. Jatoba, The non-additivity of the Tsallis q-logarithm as a change of base, preprint, Zenodo (2026). doi:10.5281/zenodo.25173465.
\item A. R\'enyi, On measures of entropy and information, in \emph{Proceedings of the Fourth Berkeley Symposium on Mathematical Statistics and Probability}, vol.~1 (University of California Press, Berkeley, 1961), pp.~547--561.
\item P. Tempesta, Group entropies, correlation laws, and zeta functions, \emph{Physical Review E} \textbf{84}, 021121 (2011).
\end{enumerate}

\end{document}